\documentclass[
twocolumn]{aastex701}

\usepackage{amsmath, amssymb}

\makeatletter\g@addto@macro\frontmatter@abstractfont{\leftskip=34pt}\makeatother
\begin{document}

\title{Validating {\it Gaia}'s Cold Jupiters around Hot Stars with Pulsation Timing}

\author[0000-0001-9985-0643]{Caleb Lammers}
\affiliation{Department of Astrophysical Sciences, Princeton University, 4 Ivy Lane, Princeton, NJ 08540, USA}
\email{caleb.lammers@princeton.edu}

\author[0000-0002-4265-047X]{Joshua N.\ Winn}
\affiliation{Department of Astrophysical Sciences, Princeton University, 4 Ivy Lane, Princeton, NJ 08540, USA}
\email{jnwinn@princeton.edu}

\shorttitle{{\it Gaia}'s Exoplanets and PTVs}
\shortauthors{Lammers \& Winn}

\begin{abstract}

The demographics of giant planets as a function of orbital separation and stellar mass provide clues about the physics of planet formation. Surveys have discovered hundreds of giant planets orbiting Sun-like stars at distances from $1$\,--\,$10$\,au, a range spanning the water-ice line of protoplanetary disks. However, little is known about such planets orbiting intermediate-mass main-sequence stars. {\it Gaia}'s fourth data release includes $178$ astrometric planet candidates around stars with effective temperatures of $7000$\,--\,$8500$\,K. Confirming them with the Doppler method is challenging because of the stars' rapid rotation. Fortunately, the coherent pulsations of $\delta$ Scuti stars can serve as clocks, betraying the stars' line-of-sight motion through variations in light-travel time. We searched {\it TESS} photometry of $52$ of these stars for pulsation timing variations. We confirmed one planet, ASOI-06624\,b, with a mass of $12.4^{+1.7}_{-1.3}\,M_\mathrm{J}$. Although two orbital periods are compatible with the data ($4.3$ and $9.2$~years), the inferred planet mass is nearly identical in the two solutions. We also identified five likely stellar binaries masquerading as planets, accounting for $9.6$\% of our timing sample. In $19$ additional systems, the data favor a dark substellar companion over a stellar twin.

\end{abstract}


\section{Introduction}
\label{sec:intro}

Where do giant planets typically reside within their planetary systems? For Sun-like stars, giant-planet occurrence $dN/d\log a$ appears to have a broad peak at a few au \citep{Fernandes2019, Fulton2021}. It is tempting to associate this peak with the location of the water-ice line in the protoplanetary disk, which plays a starring role in the core-accretion theory of giant planet formation \citep[e.g.,][]{Pollack1996, IdaLin2004}. This interpretation can be tested by investigating whether the peak occurrence location varies with stellar mass. If the ice line sets the preferred orbital distance, this distance should increase roughly in proportion to stellar mass \citep{Ida&Lin2005, Kennedy&Kenyon2008, Mulders2015}.

Extending planet demographic studies to intermediate-mass main-sequence stars is challenging. Planets at $1$\,--\,$10$~au are too far from their stars for transit surveys to be productive \citep{Gaudi2005, Beatty&Gaudi2008, ForemanMackey2016}, and generally too close to their stars for direct imaging \citep{Lafreniere2007, Vigan2012, Nielsen2019}. Doppler surveys are also ineffective because stars more massive than about $1.3~M_\odot$ usually lack narrow absorption lines, due to rapid rotation \citep{Galland2005, Lagrange2009, BeyerWhite2024}. One successful strategy has been to monitor these stars after they have evolved into cooler, more slowly rotating subgiants or giants \citep[e.g.,][]{Johnson2007, Johnson2011, Reffert2015}. By combining the results of several Doppler surveys of evolved stars, \citet{Wolthoff+2022} found a peak in giant-planet occurrence at periods of $700$\,--\,$800$\,days, corresponding to $2$~au for a $2~M_\odot$ star.

\begin{figure*}
\centering
\includegraphics[width=0.95\textwidth]{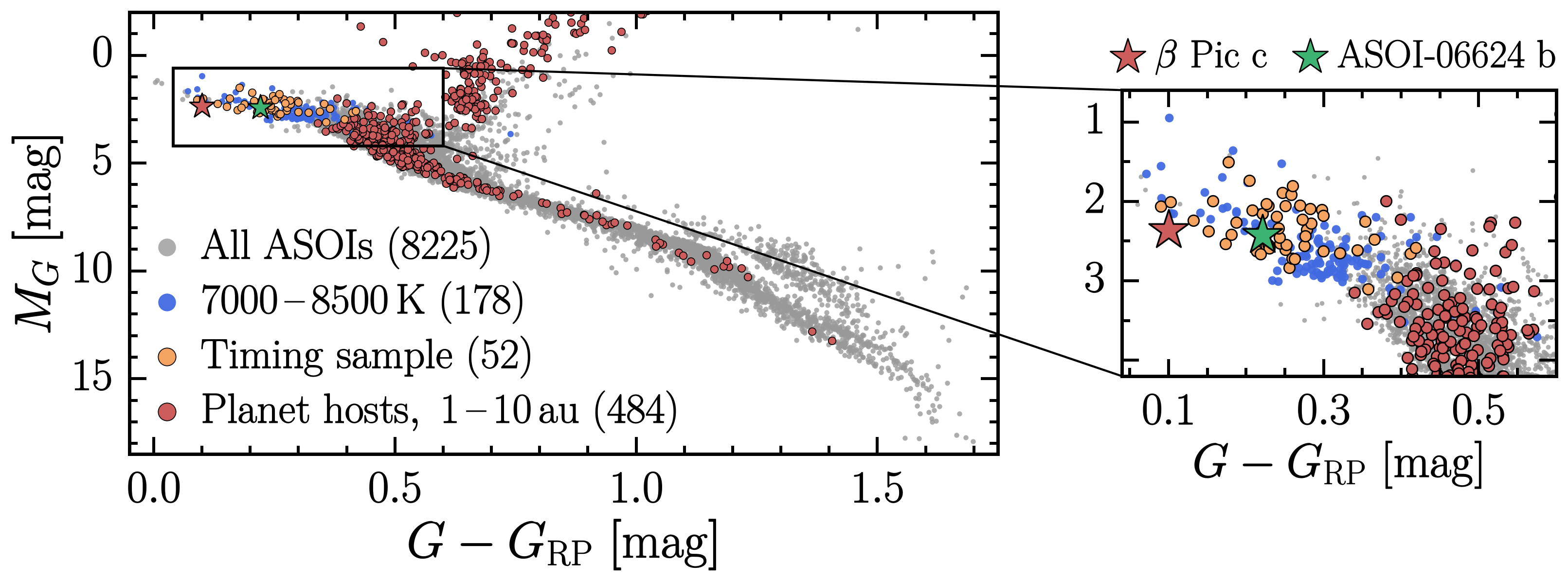}
\caption{{\it Gaia} color-magnitude diagram for the hosts of known planets with $a\,{=}\,1$\,--\,$10$\,au (red points), the $8{,}225$ {\it Gaia} DR4 Astrometric Objects of Interest (gray), and stars for which {\it TESS}-detected pulsations are potentially useful for planet confirmation (orange). The right panel enlarges the region surrounding the planet candidate hosts with effective temperatures between $7000$ and $8500$\,K (blue). The stars mark the hosts of $\beta$~Pic~c (red) and ASOI-06624~b (green), the planet we confirmed with pulsation timing.}
\label{fig:HR_diagram}
\end{figure*}

Searches for planets around evolved stars have limitations as a probe of planet formation. As a star ascends the red giant branch, tidal interactions can shrink the orbits of planets within a few au and even lead to engulfment \citep[e.g.,][]{VillaverLivio2009, Kunitomo2011, Mustill&Villaver2012}. Furthermore, some giants exhibit intrinsic spectral variations with periods of a few years that can be mistaken for radial-velocity signals of giant planets \citep{Hatzes2018}. Thus, surveys of giant planets around intermediate-mass stars on the main sequence ($1.3$\,--\,$2.0\,M_\odot$) would be clarifying. Figure~\ref{fig:HR_diagram} illustrates the scarcity of known planets orbiting hot main-sequence stars at distances of a few au. Prior to our work, $\beta$ Pic~c was the only confirmed planet between $1$ and $10$~au around a star with  $T_\mathrm{eff}\,{=}\,7000$\,--\,$8500$\,K.\footnote{According to the NASA Exoplanet Archive \citep{Christiansen2025}, accessed December 16, 2026.}

Astrometry is well suited to finding cold Jupiters -- giant planets in au-scale orbits -- around hot stars. Precise positional measurements are unaffected by broad absorption lines, and the size of the star's reflex orbit grows in proportion to orbital separation. {\it Gaia}'s fourth data release includes many astrometric planet candidates around hot stars \citep{Sozzetti2026}. However, there is a significant complication: {\it Gaia} often cannot distinguish between a single star with a low-mass companion and an unresolved pair of stars with similar masses and luminosities \citep{Segransan2026}. In the latter case, the photocenter remains close to the center of mass even though the stars follow much larger orbits. Spectroscopic follow-up observations can distinguish these cases \citep[see, e.g.,][]{Marcussen2023, Stefansson2025, Marcussen2026}, but for hot stars, rotational line broadening remains an obstacle.

Fortunately, many stars in this temperature range are $\delta$ Scuti pulsators \citep{Breger1979, Rodriguez&Breger2001, Murphy2019}. Those with coherent pulsations can serve as clocks that allow the star's line-of-sight motion to be tracked through variations in light-travel time \citep{vanGenderen1967, Barnes&Moffett1975, Murphy2014}. Pulsation timing has provided hundreds of stellar binaries \citep{Murphy2018, Dholakia2025}, at least one candidate compact object \citep{Lv2026}, and a few brown dwarf/planet candidates \citep{Wilson2026}.\footnote{DR4 offers an independent check on these candidates (Section~\ref{sec:prev_PTV_candidates}).}
Here, we describe our effort to use pulsation timing variations (PTVs) to discriminate between giant planets and near-twin binaries among {\it Gaia}'s astrometric planet candidates.

\begin{figure*}
\centering
\includegraphics[width=0.95\textwidth]{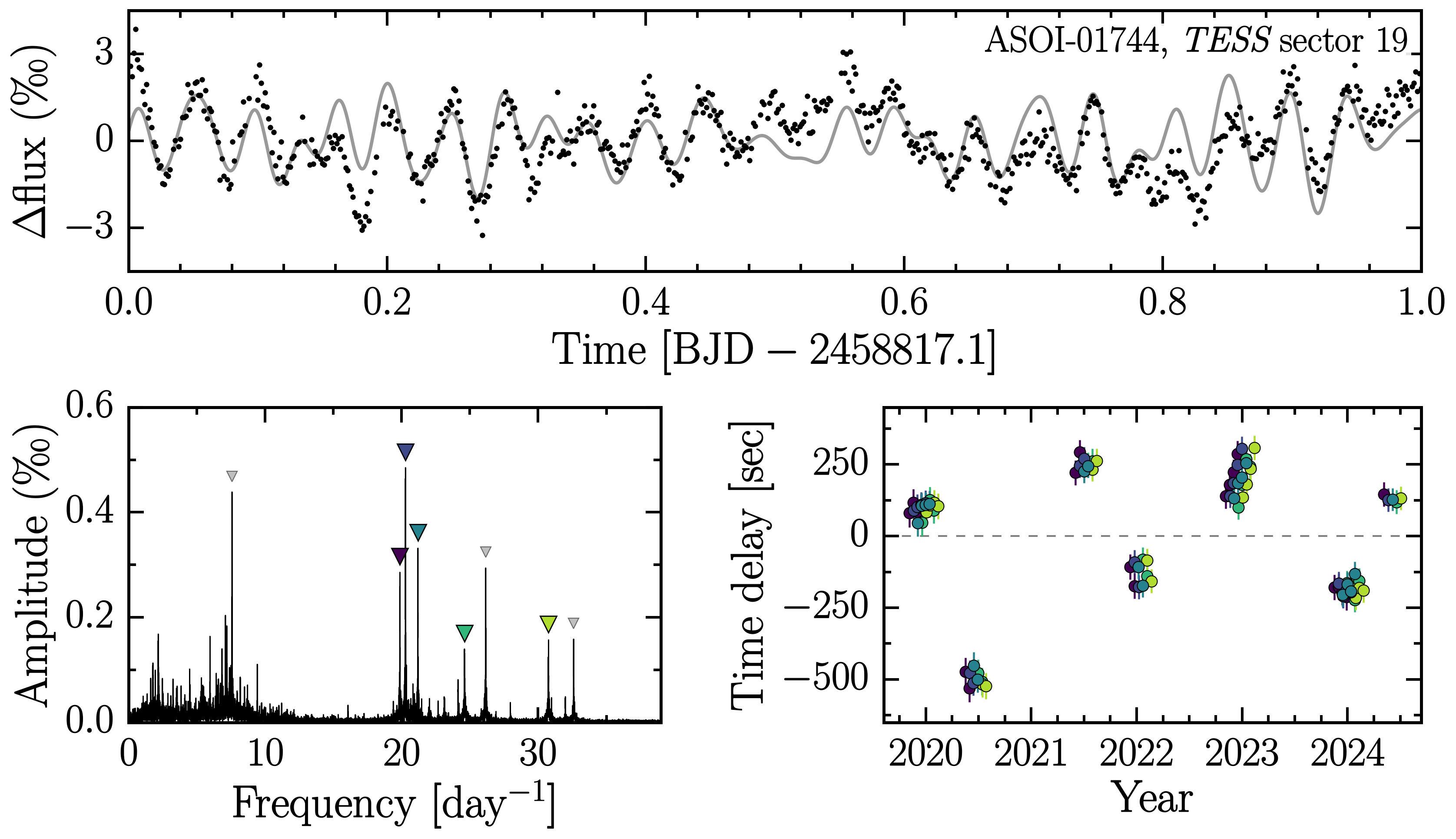}
\caption{A one-day segment of ASOI-01744's {\it TESS} light curve (black) with the sum-of-sines pulsation model (gray). The periodogram identified eight significant pulsation modes (bottom left), five of which are suitable for precise timing (non-gray). The time delays measured for each mode, across $10$ {\it TESS} sectors, are shown in the bottom right panel. Horizontal offsets between measurements from different pulsation modes were included for ease of visualization. {\it TESS} detected ${\sim}\,500$\,sec timing delays in the pulsations of this star.}
\label{fig:pulsations_01744}
\end{figure*}

\section{Sample and data}
\label{sec:sample}

Of the $8{,}225$ Astrometric Objects of Interest (ASOIs) in the {\it Gaia} DR4 exoplanet catalog \citep{Sozzetti2026}, there are $178$ with host stars having effective temperatures between $7000$ and $8500$\,K (from the DR4 source catalog), a range spanning most of the $\delta$~Scuti instability strip on the main sequence \citep{Murphy2019}. Light curves from the {\it Transiting Exoplanet Survey Satellite} ({\it TESS}; \citealt{Ricker2015, Ricker2026}) are available for $177$ of these $178$ stars. For each star and each sector of {\it TESS} data, we selected the light curve with the finest time sampling. Whenever there were multiple versions of light curves with the same cadence, we gave first priority to the version produced by the Science Processing Operations Center (SPOC; \citealt{Jenkins2016}), followed by TESS-SPOC \citep{Caldwell2020}, and the Quick-Look Pipeline (QLP; \citealt{Huang2020, Kunimoto2021, Han2023}). Data were retrieved using the \texttt{lightkurve} package \citep{Lightkurve2018}. For some of the most recent {\it TESS} sectors, mission light curves are not yet available. With the help of the \texttt{TESScut} code \citep{Brasseur2019}, we created our own light curves from the images: we summed the flux in a circular aperture centered on the star with a radius of $2$~pixels; subtracted the background using a larger $15\,{\times}\,15$ pixel grid, which was smoothed in $1.7$~hour bins; and  discarded light curve segments in which the scatter was larger than twice the median scatter.\footnote{The timestamps for {\it TESS} cutouts have barycentric time corrections applied based on the central pixel of the CCD. To achieve the precision needed for our analysis, we redid the correction using the stars' coordinates.}

We searched for useful pulsations in two steps. First, we restricted our attention to light curves with a cadence of $600$~sec or shorter, normalized each sector by its median flux, subtracted a running median ($0.5$~day bins), and removed ${>}\,5\sigma$ outliers. We computed a Lomb-Scargle periodogram of the entire, multi-sector time series over the frequency range $5$\,--\,$70$~days$^{-1}$. For $94$ stars, at least one peak had an amplitude exceeding five times the local noise level in the amplitude spectrum (within ${\pm}\,2.5$\,days$^{-1}$), a threshold motivated by \citet{Baran&Koen2021}. We discarded signals that were judged to be due to neighboring stars based on the {\it TESS} images. Next, we examined the data from individual sectors to determine which pulsation modes were stable over a suitably long time. We retained modes for which:
\begin{itemize}
    \item the periodogram signal-to-noise ratio exceeded five in at least three sectors;
    \item the pulsation amplitude varied by ${<}\,7$\% between continuous segments of {\it TESS} observations; and
    \item after fitting all modes, the largest residual amplitude within $0.25$~days$^{-1}$ was ${<}\,30$\% of the mode's amplitude.
\end{itemize}
At least one mode met these requirements for $52$ of the $178$ stars in the $7000$\,--\,$8500$\,K range (Figure~\ref{fig:HR_diagram}). We included {\it TESS}'s $1800$~sec data for modes with frequencies ${<}\,38$\,days$^{-1}$. The number of qualifying modes per star ranged from $1$ to $11$, with a median of $4$.

For each of the $52$ stars in the timing sample, we obtained the along-scan positions, uncertainties, scan angles, and parallax factors from the {\it Gaia} DR4 epoch astrometry catalog \citep{Hernandez2026}. We combined the CCD measurements from each field-of-view transit using inverse-variance weighting and removing ${>}\,5\sigma$ outliers.

\section{Pulsation timing}
\label{sec:timing}

We divided each {\it TESS} light curve into continuous (${\approx}\,13$\,day) segments at gaps larger than $0.5$~days. Within each segment $j$, we fit all $N_\mathrm{m}$ detected pulsation modes simultaneously, along with a linear trend:
\begin{equation}
    F_j(t) = B_j + D_j (t-t_j) +
    \sum_{k = 1}^{N_\mathrm{m}} A_{jk} \sin(2\pi f_k t + \phi_{jk}),
\end{equation}
where $t_j$ is the mean time of the segment. We fixed the frequencies $f_k$ at values obtained by fitting all modes simultaneously to the full light curve, and allowed the amplitudes and phases to vary from segment to segment. The formal phase uncertainties were estimated using the covariance matrix from the multi-sinusoid fit. We enlarged the phase uncertainties by adding a term in quadrature to each mode's formal uncertainty, based on the agreement between the modes. Because time delays are shared by all modes, we used the disagreements in their implied time delays to assign the excess uncertainties. For stars with a single mode, the excess uncertainty was assigned using comparison modes that did not pass our strict quality cuts, if possible. If fewer than three modes were detected in total, the level of excess uncertainty was determined by the requirement that a linear phase-versus-time model provided an adequate fit.

Orbit fits were performed using each pulsation mode's phase and uncertainty data. For the purposes of visualization (and the excess noise calculation), we converted the phase measurements into time delays,
\begin{equation}
    \Delta \tau_{jk} =
    \frac{\phi^0_k - \phi_{jk} + 2\pi n_{jk}}{2\pi f_k},
    \qquad \sigma_{\tau,jk}=\frac{\sigma_{\phi,jk}}{2\pi f_k},
  \label{eq:timedelay}
\end{equation}
where $\phi^0_k$ is the mode's arbitrary zero point and $n_{jk}$ is the cycle number. Figure~\ref{fig:pulsations_01744} illustrates the procedure for ASOI-01744.

\section{Orbit modeling}
\label{sec:orbit_modeling}

{\it Gaia} measures the sky-plane motion of the photocenter, and pulsation timing measures the line-of-sight motion of the pulsating star. We designate the pulsator as star~1 and its companion as star~2. The semi-major axis $a_1$ of the pulsating star's orbit, and the angular semi-major axis $\alpha_0$ of the photocenter's orbit, are
\begin{equation}
  a_1 = a\,\frac{q}{1+q},\qquad
  \alpha_0 = \varpi \, \frac{a}{\mathrm{au}}
  \left|\frac{q}{1+q}-\frac{\mathcal F}{1+\mathcal F}\right|,
  \label{eq:photoorbit}
\end{equation}
where $a$ is the semi-major axis of the relative orbit, $q\,{=}\,M_2/M_1$ is the mass ratio, $\mathcal{F}\,{=}\,F_2/F_1$ is the flux ratio, and $\varpi$ is the parallax. The light-travel time variations have a characteristic scale
\begin{equation}
  \frac{a_1\sin i}{c} =
  \frac{\alpha_0\sin i}{\varpi}\,
  \frac{q}{1+q}\,
  \left|\frac{q}{1+q}-\frac{\mathcal F}{1+\mathcal F}\right|^{-1}
  \frac{\mathrm{au}}{c},
  \label{eq:ltt-amplitude}
\end{equation}
where $i$ is the orbital inclination. For a dark companion ($\mathcal F=0$), 
\begin{equation}
  \frac{a_1\sin i}{c} =
  \frac{\alpha_0\sin i}{\varpi}\,
   \frac{\mathrm{au}}{c}.
  \label{eq:darkscale}
\end{equation}
In this case, the astrometric orbit and parallax predict the time delays independently of the host mass. A near-twin binary with the same $\alpha_0$, $\varpi$, and $i$ would be accompanied by much larger time delays, due to the near-cancellation of the mass and light fractions.

The orbit parameters were constrained directly from the phase data, without converting them to time delays. For the $j$th segment of {\it TESS} data, we modeled the phase of each mode $k$ as
\begin{equation}
  \phi_{jk} = \phi^0_k + 2\pi\,\delta\!f_k\,(t_j - t_0) - 2\pi f_k z_1(t_j)/c \pmod{2\pi},
  \label{eq:timingmodel}
\end{equation}
where $z_1$ is the line-of-sight displacement of the pulsator and $\phi^0_k$ is the mode's arbitrary phase zero point. The $\delta\!f_k$ term allows for a small error in the adopted mode frequency $f_k$. Because the number of pulsation cycles between segments of observations was not known in advance, we summed the likelihood over all cycle numbers consistent with the data.

For each system we fitted two models: a dark-companion model (a single star with a planet or brown dwarf) and a bright-companion model (a near-twin binary). The latter model includes a parameter $\Delta m$ representing the magnitude deviation from an approximate main-sequence mass-luminosity relationship,
\begin{equation}
  \mathcal F = q^4\,10^{-0.4\Delta m}.
  \label{eq:fluxratio}
\end{equation}
We assigned $\Delta m$ a Gaussian prior, with a mean of zero and a standard deviation of $0.3$~mag \citep[e.g.,][]{Eker2018, GaiaCollaborationML2026}.

\begin{figure*}
\centering
\includegraphics[width=0.95\textwidth]{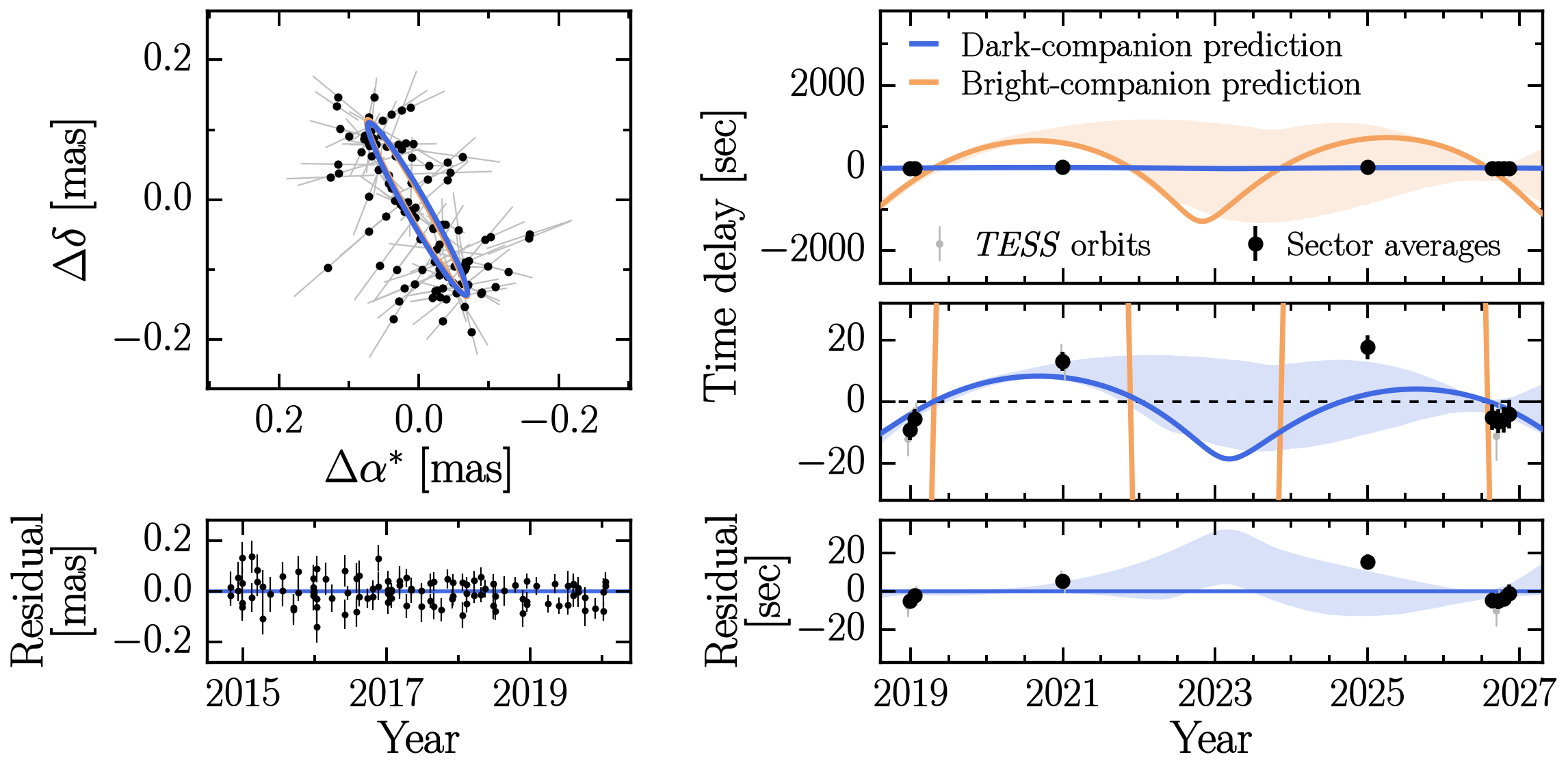}
\caption{{\it Gaia} DR4 astrometry (left) and {\it TESS} pulsation timing variations (PTVs; right) for {\it Gaia} ASOI-06624. The sky-plane plot was made by projecting the along-scan residuals onto the dark-companion orbital solution (blue). The dark-companion model fitted to the {\it Gaia} data predicts ${\sim}\,10$\,sec PTVs, which agree quantitatively with the {\it TESS} data. A twin-binary model fits the {\it Gaia} data (orange), but predicts ${\sim}\,1000$\,sec PTVs that are incompatible
with the data. Instead, {\it TESS} detected small PTVs with a $\Delta \chi^2\,{=}\,55$ preference over a no-PTV model. In a joint fit, the dark-companion model is preferred by $\Delta \chi^2\,{=}\,30$.}
\label{fig:ASOI06624}
\end{figure*}

\begin{figure*}
\centering
\includegraphics[width=0.95\textwidth]{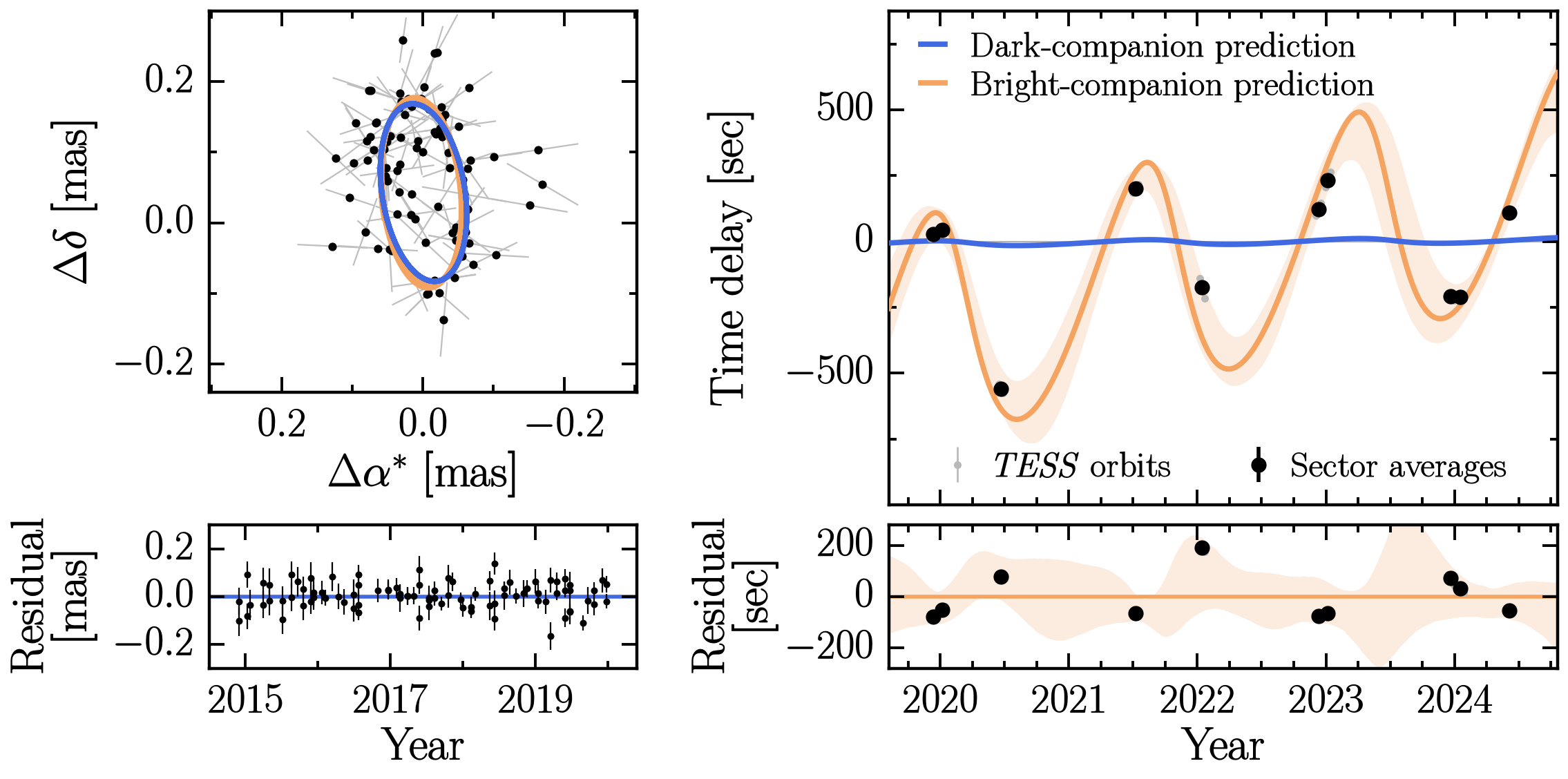}
\caption{{\it Gaia} DR4 astrometry (left) and {\it TESS} pulsation timing variations (PTVs; right) for {\it Gaia} ASOI-01744. The sky-plane plot was made by projecting the along-scan residuals onto the dark-companion orbital solution (blue). The dark-companion model fitted to the {\it Gaia} data predicts ${\sim}\,10$\,sec PTVs. The twin-binary model predicts PTVs with an amplitude of ${\sim}\,500$\,sec (orange), which agree quantitatively with {\it TESS}'s measurements. In a joint fit, the bright-companion model lowers $\chi^2$ by $15{,}536$ relative to the dark-companion model.}
\label{fig:ASOI01744}
\end{figure*}

The two models were fitted to the astrometric data alone, and then jointly to the astrometry and the pulsation phases. The astrometry-only fits yielded predictions for the time delays under each hypothesis, and the joint fits allowed the timing data to constrain the orbit. In both models, $M_1$ was fixed at the value from the {\it Gaia} DR4 non-single-star catalog \citep{Arenou2026}. The orbital elements were the period $P$, eccentricity $e$, inclination $i$, angles $\Omega$ and $\omega$ of the pulsator's orbit, and mean argument of latitude $\lambda_0\,{=}\,\omega\,{+}\,M_0$, where $M_0$ is the mean anomaly at J2017.5. We also fitted for parallax, position, proper motion, and astrometric jitter; the linear parameters were handled analytically. We adopted a log-uniform prior on orbital period, along with uniform priors on $\cos i$, companion mass, eccentricity, and other parameters (see the tables in Appendix~\ref{sec:parameters}).

We used the \texttt{gaiamockplus} code,\footnote{Available at \url{https://github.com/CalebLammers/gaiamockplus} and built on \texttt{gaiamock} \citep{ElBadry2024}.} and computed posterior distributions and Bayesian evidence with \texttt{dynesty} \citep{Speagle2020}. For each fit, we combined eight independent static nested-sampling runs, each with $1{,}000$ live points, multi-ellipsoid bounding, and random-direction slice sampling. We stopped a run when the estimated remaining contribution to $\ln Z$ fell below $0.05$.

\section{Analysis}
\label{sec:analysis}

In most cases, the dark- and bright-companion models fit the {\it Gaia} astrometry comparably well, yet their predictions for the pulsation timing variations often differed by orders of magnitude. Figures~\ref{fig:ASOI06624} and \ref{fig:ASOI01744} illustrate two ways in which the pulsation timing data helped: by detecting the small PTVs expected for a planet and by detecting the large PTVs expected for a stellar twin. We considered the PTVs to be detected, at least marginally, when the orbital model improved the timing $\chi^2$ by more than $10$ units relative to a model with no orbital delays. Nineteen of the $52$ stars met this criterion. For many systems, the timing precision ruled out large delays without being able to detect the small delays a planet would induce.

To compare the joint fits, we computed $\Delta\chi^2\,{=}\,\chi^2_\mathrm{bright}\,{-}\,\chi^2_\mathrm{dark}$ and $\ln B\,{=}\,\ln Z_\mathrm{dark}\,{-}\,\ln Z_\mathrm{bright}$, where $Z$ is the Bayesian evidence. Positive values of either statistic indicate a preference for a dark companion. Additionally, to quantify the models' predictive power, we computed the fraction $p$ of the astrometry-only posterior samples for which the timing $\chi^2$ was within $10$ units of the minimum value. We defined
\begin{equation}
 f_\mathrm{dark} = \frac{p_\mathrm{dark}}{p_\mathrm{dark}+p_\mathrm{bright}}.
 \label{eq:fdark}
\end{equation}
Twenty systems had evidence for a dark companion ($\ln B\,{>}\,5$), and in each case, $f_\mathrm{dark}\,{>}\,0.95$. A stellar twin was favored for $6$ systems ($\ln B\,{<}\,-5$ and $f_\mathrm{dark}\,{<}\,0.10$). Table~\ref{tab:dark_or_bright} summarizes the results.

\subsection{A confirmed planet}

Only ASOI-06624 satisfied all three criteria we adopted for secure planet confirmation: PTVs were detected robustly ($\Delta\chi^2_\mathrm{PTV}\,{>}\,10$) and did not rely on a single pulsation mode, the dark-companion model predicted the delays more accurately ($f_\mathrm{dark}\,{>}\,0.99$), and the dark-companion model provided a better joint fit ($\ln B\,{>}\,5$, $\Delta \chi^2\,{>}\,10$).

For ASOI-06624 (Figure~\ref{fig:ASOI06624}), the observed delays agree with the planetary predictions, which are of order $10$~sec. A near-equal twin binary would have exhibited delays of order $1000$~sec, based on fits to the {\it Gaia} data. Fitting both datasets drives the binary model to a solution with $P\,{\approx}\,30{,}000$~days and $e\,{\approx}\,0.95$, with periastron occurring near the middle of the {\it Gaia} observing interval.\footnote{The prior allowed for a maximum eccentricity of $0.95$. Increasing the limit to $0.99$ did not meaningfully change the $\ln B$, $\Delta \chi^2$, or $f_\mathrm{dark}$ metrics.} Still, the joint fit favors the planet model ($\Delta \chi^2\,{=}\,30.0$, $\ln B\,{=}\,15.1$), which fits with $\chi^2\,{=}\,141$ and $133$ degrees of freedom. We repeated the analysis four times, omitting one pulsation mode at a time. In every case we detected the timing signal ($\Delta\chi^2_\mathrm{PTV}\,{=}\,32$\,--\,$56$) and obtained a better joint fit with a dark companion ($\Delta\chi^2\,{=}\,25$\,--\,$32$). The orbital period is constrained to one of two solutions. In the shorter-period solution, $P\,{=}\,1579^{+43}_{-40}$\,days, $M_2\,{=}\,12.1^{+1.8}_{-1.2}\,M_\mathrm{J}$, and $e\,{=}\,0.47\,{\pm}\,0.15$, while the longer-period solution has $P\,{=}\,3346^{+450}_{-250}$\,days, $M_2\,{=}\,12.6^{+1.6}_{-1.3}\,M_\mathrm{J}$, and $e\,{=}\,0.72\,{\pm}\,0.08$. The corresponding semi-major axes are approximately 3 and 5~au, and the companion mass is nearly the same in both cases.

\subsection{Five stellar binaries}

The joint fits favored a stellar twin in six systems ($\ln B\,{<}\,-5$). In five of these, the observed delays were much larger than the dark-companion model could accommodate. The distinction was less clear for ASOI-04454, for which the bright-companion model improved $\chi^2$ by only $5.6$, despite a log Bayes factor of $-7.6$. As an example, Figure~\ref{fig:ASOI01744} shows the results for ASOI-01744. The dark-companion model predicts delays of order $10$~sec, but the observed delays are hundreds of seconds, consistent with a twin binary. The joint PTV-{\it Gaia} fit gives $\chi^2\,{=}\,149$ for $161$ degrees of freedom, indicating a satisfactory fit with overwhelming preference over the dark-companion model ($\Delta \chi^2\,{=}\,-15{,}536$).

\subsection{Gray-zone candidates}

ASOI-05871 illustrates the importance of checking the agreement among pulsation modes. Using all seven modes, we detected a strong timing signal ($\Delta\chi^2_\mathrm{PTV}\,{=}\,113$) and the dark companion provided a better joint fit ($\Delta\chi^2\,{=}\,11.4$). However, without the $28.20$~days$^{-1}$ mode, there is no evidence for PTVs ($\Delta \chi_\mathrm{PTV}^2\,{=}\,0.0$) and the preference for the dark-companion model is reduced to $\Delta \chi^2\,{=}\,4.5$. This mode provides more precise timing than the others, so the
signal may well be real --- however, because multi-mode validation was not possible, we prefer to classify ASOI-05871 as a probable but unconfirmed substellar companion.

Of the $18$ remaining systems with $\ln B\,{>}\,5$, only ASOI-03303 had confidently detected PTVs ($\Delta \chi_\mathrm{PTV}^2\,{>}\,100$, with $88$ coming from a single pulsation mode). In this case, the joint fits of the dark- and bright-companion models were equally successful. The same was true for the other three $\ln B\,{>}\,5$ ASOIs with borderline PTV detections (ASOI-07854, 04736, and 04354).

In four of the $14$ cases in which PTVs were not detected, the upper limit places stringent constraints on the bright-companion model; these cases are ASOI-05173, 05502, 04758, and 05175. For these systems, the twin-binary model struggles to accommodate the small observed PTVs. Thus, while twin binaries seem unlikely, a spurious astrometric orbit remains possible.

For $26$ of the $52$ candidates, the timing data could not clearly distinguish the two models. We detected possible PTVs in $7$ of these systems, and found no significant variations in the other $19$ systems.

\subsection{Assessing earlier PTV candidates}
\label{sec:prev_PTV_candidates}

The PTV-{\it Gaia} synergy also works in the reverse direction: {\it Gaia} astrometry can test the PTV-based detections of binaries. Indeed, the PTV planet candidate KIC 7917485 was revealed to be a binary star using DR3 data \citep{Arenou2023}. Towards this end, we repeated our analysis on the nine substellar companion candidates of \citet{Wilson2026}. For five candidates, the {\it Gaia} astrometry is inconsistent with the published orbital solutions. For two others (TIC~306736789 and HD~156295), the published PTV-based parameters are strongly disfavored, although lower masses remain possible. For TIC~75964951, {\it Gaia} detected orbital motion with characteristics that differ significantly from those inferred from pulsation timing.

TIC~38635760 is the most concordant case: {\it Gaia} detected a large signal with a period of $1400$~days, which could be due to a brown dwarf ($39.5^{+3.9}_{-3.4}~M_\mathrm{J}$) or a stellar companion ($1.40^{+0.14}_{-0.13}\,M_\odot$). The dark-companion model has more predictive power ($f_\mathrm{dark}\,{>}\,0.99$), but the PTV signal is small ($\Delta \chi_\mathrm{PTV}^2\,{=}\,1.3$) and the two models fit almost equally well ($\Delta \chi^2\,{=}\,5.0$). Thus, the nature of this companion is still somewhat uncertain.

Relatedly, \citet{Lv2026} presented a PTV-based discovery of a neutron star/black hole candidate around the bright $\delta$ Scuti star TIC~160582982. We recovered the highly significant PTVs ($\Delta \chi_\mathrm{PTV}^2\,{=}\,10{,}917$). However, the {\it Gaia} photocenter traces out an orbit with a semi-major axis that is only $32\,{\pm}\,2$\% of the size of the pulsator's semi-major axis. For a dark companion, the two semi-major axes would be equal. The joint fit strongly favors a luminous
companion ($\Delta \chi^2\,{=}\,-565$; $\ln B\,{=}\,-105$).

\section{Discussion}
\label{sec:discussion}

{\it Gaia} promises to be transformative for exoplanet demographics thanks to its scale, uniformity, and access to planets that are not amenable to other techniques -- including wide-orbiting giant planets around intermediate-mass stars, the subject of this paper. There is some irony in the use of stellar pulsations, long regarded as an impediment to Doppler planet searches, to confirm planets around stars that are resistant to precise Doppler measurements.

Of the $178$ {\it Gaia} DR4 astrometric planet candidates with host star temperatures of $7000$\,--\,$8500$\,K, $52$ were amenable to pulsation timing with {\it TESS}. We identified five stellar twins among these $52$ candidates. They account for $9.6$\% of the timing sample and $2.8$\% of the full sample of $178$. Assuming the presence of pulsations does not affect astrometric planet detection, this minimum false-positive rate may be representative of {\it Gaia}'s planets around hot stars. It is larger than was predicted by simulations of DR4 for stars of this type (${\sim}\,2$\% based on the simulated catalog of \citealt{Lammers&Winn2026}), for reasons yet to be explored.

One of the motivations for studying planets around hot stars is to learn whether the peak in giant-planet occurrence shifts outward with increasing stellar mass. Our $20$ probable dark companions from PTVs provide a first look: they orbit at $2$\,--\,$5$\,au around their $1.4$\,--\,$1.7\,M_\odot$ host stars. However, the sample size is modest, and there is a strong selection function at play. The prospects for this analysis will improve considerably with {\it Gaia} DR5, which will nearly double the time span of the astrometric observations, and is predicted to expand the number of astrometric planet detections by an order of magnitude \citep{Lammers&Winn2026}. With a sufficiently large sample and a well-characterized selection function, it may become possible to determine whether we found planets between $2$ and $5$~au because that is where they were easiest to find, or because that is where giant planets around intermediate-mass stars commonly reside.

\begin{acknowledgments}

We are grateful to the {\it Gaia} team for producing a dataset of remarkable scientific value. We thank Gaspar Bakos, Shishir Dholakia, and Juan Ignacio Espinoza-Retamal for helpful discussions. C.L. acknowledges support from a Natural Sciences and Engineering Research Council of Canada (NSERC) Postgraduate Scholarship.

This work has made use of data from the European Space Agency (ESA) mission Gaia (\url{https://www.cosmos.esa.int/gaia}), processed by the Gaia Data Processing and Analysis Consortium (DPAC, \url{https://www.cosmos.esa.int/web/gaia/dpac/consortium}). Funding for the DPAC has been provided by national institutions, in particular the institutions participating in the Gaia Multilateral Agreement.

We are pleased to acknowledge that the work reported in this paper was substantially performed using the Princeton Research Computing resources at Princeton University, which is a consortium of groups led by the Princeton Institute for Computational Science and Engineering (PICSciE) and the Office of Information Technology’s Research Computing.

Anthropic’s AI tool ``Claude Opus 5.5'' was used for code development and literature review. OpenAI's tool ``GPT-6.3 Astra'' was used to suggest stylistic and organizational changes to the text. AI-generated content was reviewed and edited by the authors, who take responsibility for the content of this manuscript.

\end{acknowledgments}

\appendix
\restartappendixnumbering

\section{Parameters and verdicts}
\label{sec:parameters}

\begin{deluxetable*}{rrccccccc}
\tabletypesize{\scriptsize}
\setlength{\tabcolsep}{6pt}
\tablecaption{Results of the PTV Calculation\label{tab:dark_or_bright}}
\tablehead{
\colhead{ASOI} & \colhead{TIC} & \colhead{Modes} & \colhead{Sectors} & \colhead{Timespan} & \colhead{PTV significance} & \colhead{Bright $-$ dark} & \colhead{Bayes factor} & \colhead{$f_\mathrm{dark}$} \\[-0.125in]
\colhead{} & \colhead{} & \colhead{} & \colhead{} & \colhead{(yr)} & \colhead{$\Delta\chi^2_\mathrm{PTV}$} & \colhead{$\Delta\chi^2$} & \colhead{$\ln B$} & \colhead{}
}
\startdata
\multicolumn{9}{c}{Probable dark companions ($20$ systems)} \\
\hline
05173 & 298546984 & 4 & 5 & 4.1 & $0.0$ & $27.4$ & $17.6$ & $1.00$ \\
05871 & 182581458 & 7 & 10 & 7.8 & $113$ & $11.4$ & $15.2$ & $1.00$ \\
06624 & 172308570 & 4 & 8 & 7.9 & $54.5$ & $30.0$ & $15.1$ & $1.00$ \\
05502 & 235631724 & 1 & 5 & 7.0 & $5.2$ & $11.3$ & $14.8$ & $1.00$ \\
05995 & 190158777 & 3 & 8 & 7.8 & $1.3$ & $1.9$ & $12.2$ & $1.00$ \\
04758 & 589826 & 1 & 6 & 7.9 & $0.3$ & $11.4$ & $11.9$ & $1.00$ \\
05471 & 78776820 & 10 & 9 & 7.7 & $-0.7$ & $4.6$ & $11.6$ & $1.00$ \\
05806 & 192263424 & 11 & 7 & 7.8 & $1.1$ & $3.7$ & $11.4$ & $1.00$ \\
05159 & 272788003 & 4 & 9 & 7.7 & $6.5$ & $-0.9$ & $11.3$ & $1.00$ \\
05175 & 439927667 & 2 & 6 & 6.1 & $-0.2$ & $10.0$ & $10.5$ & $0.99$ \\
01095 & 426416633 & 3 & 3 & 4.1 & $0.2$ & $8.6$ & $10.0$ & $1.00$ \\
04989 & 229139161 & 7 & 10 & 7.9 & $1.2$ & $4.5$ & $9.4$ & $1.00$ \\
01734 & 172223017 & 4 & 8 & 4.0 & $3.2$ & $9.1$ & $8.3$ & $1.00$ \\
02766 & 350993264 & 2 & 8 & 5.0 & $1.4$ & $0.1$ & $8.0$ & $0.99$ \\
05531 & 382071696 & 7 & 9 & 6.9 & $4.6$ & $1.0$ & $7.9$ & $0.98$ \\
07854 & 161028522 & 7 & 7 & 4.6 & $17.9$ & $2.9$ & $7.8$ & $0.98$ \\
01644 & 87160359 & 4 & 3 & 5.0 & $6.5$ & $1.7$ & $7.5$ & $0.95$ \\
04736 & 149680568 & 11 & 9 & 7.9 & $10.8$ & $0.2$ & $6.4$ & $1.00$ \\
03303 & 172404736 & 8 & 7 & 7.9 & $117$ & $0.0$ & $6.0$ & $0.99$ \\
04354 & 142260972 & 9 & 6 & 6.9 & $14.6$ & $-0.1$ & $5.2$ & $0.95$ \\
\hline
\multicolumn{9}{c}{Probable bright companions ($6$ systems)} \\
\hline
01744 & 141535363 & 5 & 10 & 4.5 & $20321$ & $-15536$ & $-7518$ & $0.00$ \\
02497 & 233178719 & 7 & 10 & 4.6 & $3226$ & $-1874$ & $-914$ & $0.00$ \\
04770 & 150033237 & 1 & 29 & 7.3 & $680$ & $-278$ & $-140$ & $0.00$ \\
02574 & 120362914 & 4 & 9 & 5.0 & $627$ & $-125$ & $-58.3$ & $0.00$ \\
05430 & 268658339 & 2 & 6 & 7.7 & $180$ & $-31.4$ & $-17.8$ & $0.00$ \\
04454 & 410486022 & 5 & 28 & 7.1 & $81.9$ & $-5.6$ & $-7.6$ & $0.09$
\enddata
\tablecomments{$\Delta \chi^2_\mathrm{PTV}$ is the difference in $\chi^2$ between the joint fit and a no-PTV model. This quantifies the significance with which PTVs were detected. $\Delta \chi^2$ represents the difference in $\chi^2$ for the bright companion and dark companion joint astrometry + PTV fits. A positive value indicates that the dark-companion model provides a superior fit. $\ln B$ is the natural logarithm of the Bayes factor between the dark- and bright-companion models, for the astrometry and PTVs together. Unlike $\Delta \chi^2$, it accounts for how much of each model's parameter space agrees with the data. $f_\mathrm{dark}$ quantifies the ability of the dark-companion model, fit on the {\it Gaia} data alone, to predict the observed PTVs (Equation~\ref{eq:fdark}).}
\end{deluxetable*}

\begin{deluxetable*}{lcccc}
\tabletypesize{\scriptsize}
\tablecaption{Stellar Parameters, Priors, and Posteriors for the Dark-companion Fits\label{tab:planet_posteriors}}
\tablehead{
\colhead{} & \colhead{} & \colhead{} & \multicolumn{2}{c}{ASOI-06624} \\
\cline{4-5}
\colhead{Parameter} & \colhead{Unit} & \colhead{Prior} & \colhead{{\it Gaia}} & \colhead{{\it Gaia} + PTVs}
}
\startdata
\multicolumn{5}{c}{Star} \\
\hline
TIC & \nodata & \nodata & \multicolumn{2}{c}{172308570} \\
{\it Gaia} DR4 source ID & \nodata & \nodata & \multicolumn{2}{c}{2895455986465357824} \\
Right ascension, $\alpha$ & deg & \nodata & \multicolumn{2}{c}{99.496720} \\
Declination, $\delta$ & deg & \nodata & \multicolumn{2}{c}{-28.495375} \\
$G$ & mag & \nodata & \multicolumn{2}{c}{8.32} \\
Effective temperature, $T_\mathrm{eff}$ & K & \nodata & \multicolumn{2}{c}{7318} \\
Surface gravity, $\log g$ & cgs & \nodata & \multicolumn{2}{c}{4.05} \\
Host mass, $M_\star$ & $M_\odot$ & \nodata & \multicolumn{2}{c}{1.43} \\
\hline
\multicolumn{5}{c}{Fitted parameters} \\
\hline
Parallax, $\varpi$ & mas & Uniform & $6.6169 \pm 0.0088$ & $6.6169^{+0.0086}_{-0.0088}$ \\
Period, $P$ & d & $\log\mathcal{U}(10, 10^5)$ & $1970^{+1300}_{-370}$ & $3200^{+470}_{-1610}$ \\
Eccentricity, $e$ & \nodata & $\mathcal{U}(0, 0.95)$ & $0.59^{+0.16}_{-0.17}$ & $0.696^{+0.091}_{-0.181}$ \\
Inclination, $i$ & deg & $\sin i$ & $95.7^{+3.7}_{-3.3}$ & $95.3^{+3.4}_{-3.1}$ \\
Long.\ of asc.\ node, $\Omega$ & deg & $\mathcal{U}(0, 360)$ & $209.8^{+4.1}_{-3.9}$ & $210.2^{+4.5}_{-4.2}$ \\
Arg.\ of periastron, $\omega$ & deg & $\mathcal{U}(0, 360)$ & $263 \pm 14$ & $262 \pm 11$ \\
Mean arg.\ of latitude, $\lambda_0$ & deg & $\mathcal{U}(0, 360)$ & $217^{+19}_{-11}$ & $233.2^{+8.7}_{-26.5}$ \\
Companion mass, $M_2$ & $M_\mathrm{J}$ & $\mathcal{U}(0.1, 80)$ & $11.9^{+1.8}_{-1.4}$ & $12.4^{+1.7}_{-1.3}$ \\
Astrometric jitter & $\mu$as & $\mathcal{U}(0, 500)$ & $15.4^{+8.7}_{-9.3}$ & $15.5^{+8.3}_{-9.2}$ \\
Proper motion, $\mu_{\alpha^*}$ & mas\,yr$^{-1}$ & Uniform & $-12.761^{+0.024}_{-0.011}$ & $-12.742^{+0.015}_{-0.029}$ \\
Proper motion, $\mu_\delta$ & mas\,yr$^{-1}$ & Uniform & $39.092^{+0.037}_{-0.016}$ & $39.121^{+0.024}_{-0.042}$ \\
\hline
\multicolumn{5}{c}{Derived parameters} \\
\hline
Photocenter semi-major axis, $\alpha_0$ & mas & \nodata & $0.181^{+0.096}_{-0.034}$ & $0.255^{+0.059}_{-0.088}$ \\
Semi-major axis, $a$ & au & \nodata & $3.48^{+1.40}_{-0.46}$ & $4.81^{+0.46}_{-1.78}$ \\
Characteristic delay, $a_1 \sin i/c$ & s & \nodata & $13.6^{+7.2}_{-2.5}$ & $19.1^{+4.5}_{-6.6}$
\enddata
\tablecomments{The headers ``{\it Gaia}'' and ``{\it Gaia} + PTVs'' denote fits to the {\it Gaia} astrometry alone and the combination of astrometry and PTVs, respectively.
$\mathcal{U}$: uniform; $\log\mathcal{U}$: log-uniform; $\sin i$: isotropic orientations. $\lambda_0 \equiv \omega + M_0$, where $M_0$ is the mean anomaly at J2017.5, the reference epoch of the astrometry. $\Omega$ and $\omega$ refer to the orbit of the star, and the mode preferred by the PTV data is listed. The stellar parameters are from the {\it Gaia} DR4 source catalog, and $M_\star$ is the DR4 NSS mass \citep{Arenou2026}.}
\end{deluxetable*}

The outcomes of our joint {\it Gaia} astrometry and {\it TESS} PTV analyses are summarized in Table~\ref{tab:dark_or_bright}. See Sections~\ref{sec:timing}--\ref{sec:analysis} for a description of the calculation. Parameters for systems we identified as likely dark companions are included in Table~\ref{tab:planet_posteriors}, and parameters for the likely false positives are in Table~\ref{tab:posteriors_twins}. The full tables will be made available in the published version of the paper.

\begin{deluxetable*}{lcccc}
\tabletypesize{\scriptsize}
\tablecaption{Stellar Parameters, Priors, and Posteriors for the Bright-companion Fits\label{tab:posteriors_twins}}
\tablehead{
\colhead{} & \colhead{} & \colhead{} & \multicolumn{2}{c}{ASOI-01744} \\
\cline{4-5}
\colhead{Parameter} & \colhead{Unit} & \colhead{Prior} & \colhead{{\it Gaia}} & \colhead{{\it Gaia} + PTVs}
}
\startdata
\multicolumn{5}{c}{Star} \\
\hline
TIC & \nodata & \nodata & \multicolumn{2}{c}{141535363} \\
{\it Gaia} DR4 source ID & \nodata & \nodata & \multicolumn{2}{c}{1140327668360169856} \\
Right ascension, $\alpha$ & deg & \nodata & \multicolumn{2}{c}{103.171149} \\
Declination, $\delta$ & deg & \nodata & \multicolumn{2}{c}{78.088233} \\
$G$ & mag & \nodata & \multicolumn{2}{c}{8.27} \\
Effective temperature, $T_\mathrm{eff}$ & K & \nodata & \multicolumn{2}{c}{7094} \\
Surface gravity, $\log g$ & cgs & \nodata & \multicolumn{2}{c}{3.84} \\
Host mass, $M_\star$ & $M_\odot$ & \nodata & \multicolumn{2}{c}{1.54} \\
\hline
\multicolumn{5}{c}{Fitted parameters} \\
\hline
Parallax, $\varpi$ & mas & Uniform & $5.314 \pm 0.011$ & $5.313 \pm 0.011$ \\
Period, $P$ & d & $\log\mathcal{U}(10, 10^5)$ & $600.9^{+9.9}_{-9.7}$ & $607.4 \pm 1.5$ \\
Eccentricity, $e$ & \nodata & $\mathcal{U}(0, 0.95)$ & $0.26^{+0.26}_{-0.18}$ & $0.233^{+0.017}_{-0.016}$ \\
Inclination, $i$ & deg & $\sin i$ & $61.9^{+7.0}_{-8.7}$ & $60.3^{+5.1}_{-4.9}$ \\
Long.\ of asc.\ node, $\Omega$ & deg & $\mathcal{U}(0, 360)$ & $10.5^{+8.9}_{-8.3}$ & $15.3 \pm 5.4$ \\
Arg.\ of periastron, $\omega$ & deg & $\mathcal{U}(0, 360)$ & $151^{+52}_{-57}$ & $149.9^{+5.3}_{-5.5}$ \\
Mean arg.\ of latitude, $\lambda_0$ & deg & $\mathcal{U}(0, 360)$ & $287.3^{+8.7}_{-9.2}$ & $282.3^{+3.1}_{-3.0}$ \\
Mass ratio, $q$ & \nodata & Uniform & $1.007^{+0.098}_{-0.089}$ & $0.961^{+0.077}_{-0.062}$ \\
Flux-ratio offset, $\Delta m$ & mag & $\mathcal{N}(0, 0.3)$ & $0.02 \pm 0.30$ & $-0.13^{+0.25}_{-0.22}$ \\
Astrometric jitter & $\mu$as & $\mathcal{U}(0, 500)$ & $34.9^{+7.5}_{-7.2}$ & $33.0 \pm 7.2$ \\
Proper motion, $\mu_{\alpha^*}$ & mas\,yr$^{-1}$ & Uniform & $1.4014 \pm 0.0059$ & $1.4003^{+0.0058}_{-0.0056}$ \\
Proper motion, $\mu_\delta$ & mas\,yr$^{-1}$ & Uniform & $-34.9257 \pm 0.0071$ & $-34.9267 \pm 0.0066$ \\
\hline
\multicolumn{5}{c}{Derived parameters} \\
\hline
Companion mass, $M_2$ & $M_\odot$ & \nodata & $1.55^{+0.15}_{-0.14}$ & $1.476^{+0.119}_{-0.096}$ \\
Flux ratio, $\mathcal{F}$ & \nodata & \nodata & $1.01^{+0.12}_{-0.11}$ & $0.960^{+0.096}_{-0.085}$ \\
Photocenter semi-major axis, $\alpha_0$ & mas & \nodata & $0.126^{+0.021}_{-0.017}$ & $0.124^{+0.014}_{-0.013}$ \\
Semi-major axis, $a$ & au & \nodata & $2.029^{+0.040}_{-0.038}$ & $2.027^{+0.027}_{-0.021}$ \\
Angular semi-major axis, $a\varpi$ & mas & \nodata & $10.78^{+0.21}_{-0.20}$ & $10.77^{+0.14}_{-0.12}$ \\
Characteristic delay, $a_1 \sin i/c$ & s & \nodata & $445^{+41}_{-48}$ & $430.3 \pm 6.6$
\enddata
\tablecomments{The headers ``{\it Gaia}'' and ``{\it Gaia} + PTVs'' denote fits to the {\it Gaia} astrometry alone and the combination of astrometry and PTVs, respectively.
$\mathcal{U}$: uniform; $\log\mathcal{U}$: log-uniform; $\mathcal{N}$: normal distribution; $\sin i$: isotropic orientations. $\lambda_0 \equiv \omega + M_0$, where $M_0$ is the mean anomaly at J2017.5, the reference epoch of the astrometry. $\Omega$ and $\omega$ refer to the orbit of the pulsating star, and the mode preferred by the PTV data is listed. The stellar parameters are from the {\it Gaia} DR4 source catalog, and $M_\star$ is the DR4 NSS mass \citep{Arenou2026}.}
\end{deluxetable*}

\bibliography{refs}{}
\bibliographystyle{aasjournalv7}

\end{document}